\documentclass[conference]{IEEEtran}
\IEEEoverridecommandlockouts

\usepackage{cite}
\usepackage{amsmath,amssymb,amsfonts}
\usepackage{algorithmic}
\usepackage{graphicx}
\usepackage{textcomp}
\usepackage{xcolor}
\usepackage{amsthm}
\usepackage{bm}
\def\BibTeX{{\rm B\kern-.05em{\sc i\kern-.025em b}\kern-.08em
    T\kern-.1667em\lower.7ex\hbox{E}\kern-.125emX}}

\DeclareMathOperator{\sig}{sig}
\DeclareMathOperator{\sgn}{sgn}
\DeclareMathOperator{\tr}{tr}

\newtheorem{assumption}{Assumption}
\newtheorem{theorem}{Theorem}
\newtheorem{lemma}{Lemma}

\makeatletter
\def\footnoterule{%
  \kern-3pt
  \hrule width 0.35\columnwidth height 0.4pt
  \kern 2.6pt
}
\makeatother

\begin{document}
\title{Neural-Network-Triggered Nonlinear Integral Finite-Time Sliding Mode Control for Underactuated Tower Cranes}

\author{%
\makebox[\textwidth][c]{%
\begin{tabular}{cc}
\begin{minipage}[t]{0.45\textwidth}
\vspace{0pt}
\centering
Zilong Li\\
\textit{School of Control Science and Engineering}\\
Shandong University, Jinan 250061, China\\
li2569211@163.com
\end{minipage}
&
\begin{minipage}[t]{0.45\textwidth}
\vspace{0pt}
\centering
Kai Wang\\
\textit{School of Control Science and Engineering}\\
Shandong University, Jinan 250061, China\\
wangkai639@mail.sdu.edu.cn
\end{minipage}
\end{tabular}
}
\\[0.5em]
\makebox[\textwidth][c]{%
\begin{tabular}{ccc}
\begin{minipage}[t]{0.30\textwidth}
\vspace{0pt}
\centering
Dawei Zhao\textsuperscript{\phantom{*}}\\
\textit{School of Control Science}\\
\textit{and Engineering}\\
Shandong University\\
Jinan 250061, China\\
202434918@mail.sdu.edu.cn
\end{minipage}
&
\begin{minipage}[t]{0.30\textwidth}
\vspace{0pt}
\centering
Jichen Zhang\textsuperscript{*}\\
\textit{Shandong Inspur Science}\\
\textit{Research Institute Co., Ltd.}\\
Jinan 250101, China\\
zhangjichen@inspur.com
\end{minipage}
&
\begin{minipage}[t]{0.30\textwidth}
\vspace{0pt}
\centering
Xin Ma\textsuperscript{*}\\
\textit{School of Control Science}\\
\textit{and Engineering}\\
Shandong University\\
Jinan 250061, China\\
maxin@sdu.edu.cn
\end{minipage}
\end{tabular}
}

\thanks{%
\protect\hspace*{1.2em}This work is supported by Shandong Provincial Marine Science and Technology Achievements Transfer and Transformation Center (Innovation and Entrepreneurship Community) ``Jiebang Guashuai'' Project under Grant 2024JBGS05.}
}

\maketitle

\begin{abstract}
Tower crane systems exhibit strong nonlinearity and
coupling. External disturbances and parametric uncertainties
further increase the difficulty of trajectory tracking and swing
suppression. Existing neural-network-based compensation methods can improve robustness, but the interaction between neural-network compensation and robust sliding-mode action is still not
well handled near the sliding manifold. In particular, redundant compensation may lead to steady-state fluctuations under
persistent disturbances, while delayed compensation may induce
additional swing under short-time disturbances. To address these
issues, this paper proposes a neural-network-triggered nonlinear
integral finite-time sliding mode control method for tower cranes
with spatial payload swing. A three-layer feedforward neural
network is employed to approximate the lumped uncertainty
online, and a dead-zone activation mechanism is introduced to
switch the neural-network compensation between active output
and frozen output near the sliding manifold. Theoretical analysis
shows that the closed-loop signals remain bounded and the tracking errors converge in finite time. Simulation results demonstrate
that the proposed method achieves accurate tracking, effective
swing suppression, and strong robustness under both pulse and
persistent disturbances.
\end{abstract}


\section{Introduction}
Crane systems are widely used in construction, port transportation, and industrial material handling. As typical underactuated mechanical systems, they exhibit strong nonlinearity, strong coupling, and fewer control inputs than degrees of freedom, which makes controller design and stability analysis challenging\cite{Lu2021Gain,Yang2020ShipNN,Liu2021Nonlinear}. For an underactuated tower crane system, the coupling among jib slewing motion, trolley translation, and payload swing further increases the difficulty of accurate positioning and swing suppression\cite{Liu2021Nonlinear,Zhang2022AdaptiveNN}.

Existing crane control methods mainly include trajectory planning, input shaping, adaptive control, robust control, 
sliding mode control, and neural-network-based control\cite{Fang2012MotionPlanning,Sun2016TowerUncertain,Liu2021Nonlinear}.
 Among them, trajectory-planning and path-following approaches can account for both transportation efficiency and constraint handling, 
 but they usually rely on relatively accurate models and online optimization mechanisms\cite{Fang2012MotionPlanning,Bock2014MPC,Le2017RobustAdaptive}; 
 closed-loop feedback methods can improve tracking and swing suppression by exploiting real-time state information\cite{Sun2016TowerUncertain,Xia2024Chattering,Liu2021Nonlinear,Zhang2023Robust}. 
 Although sliding mode control has strong disturbance rejection capability, simply increasing the robust gain in the presence of unknown 
 disturbances and parametric uncertainties may induce local oscillations or chattering and degrade the convergence quality near the steady state\cite{Liu2021Nonlinear,Xia2024Chattering}.

To improve control performance under complicated operating conditions,
neural networks have been used to approximate unknown nonlinearities
and lumped uncertainties online~\cite{Yang2020ShipNN,Hua2018TowerNN,Qian2024HSMA,Dong2025Blimp}. Combining neural-network
compensation with robust control can alleviate, to some extent, the local
swing caused by large robust gains~\cite{Sun2019Integral,Duong2012RNN,Qian2024HSMA}, while finite-time stability
theory and terminal sliding mode control provide effective tools for
improving convergence speed and tracking accuracy~\cite{Bhat2000Finite,Yu2005TSM,Dong2025Blimp}. 
However, how to properly coordinate neural-network compensation and robust sliding-mode action near the sliding manifold has not been adequately addressed. 
Consequently, steady-state fluctuations may arise under persistent disturbances, while delayed compensation may lead to additional swing under short-time disturbances.

To address the above issues, this paper develops a neural-network-triggered nonlinear integral finite-time sliding mode controller. The main contributions are summarized as follows.
\begin{enumerate}
    \item A neural-network-triggered nonlinear integral finite-time sliding mode control law with online uncertainty approximation is designed, and a dead-zone activation mechanism is introduced to switch the neural-network compensation between active output outside the neighborhood of the sliding manifold and frozen output inside it, so as to reduce steady-state fluctuations under persistent disturbances and mitigate compensation-induced swing under short-time disturbances;
    \item Boundedness of the closed-loop system, finite-time reachability of the sliding variable, and finite-time convergence of the actuated tracking errors on the sliding manifold are analyzed;
    \item Comparative simulations under pulse disturbances, persistent disturbances, and with/without the switching mechanism are carried out to verify the tracking, swing suppression, and disturbance rejection performance of the proposed controller.
\end{enumerate}

The remainder of this paper is organized as follows. Section II presents the system dynamics and control objectives. 
Section III gives the controller design. Section IV provides
the stability analysis. Section V presents simulation results.
Section VI concludes the paper.
\section{Problem Formulation}

\subsection{System Dynamics}
\begin{figure}[!t]
    \centering
    \includegraphics[width=0.80\linewidth]{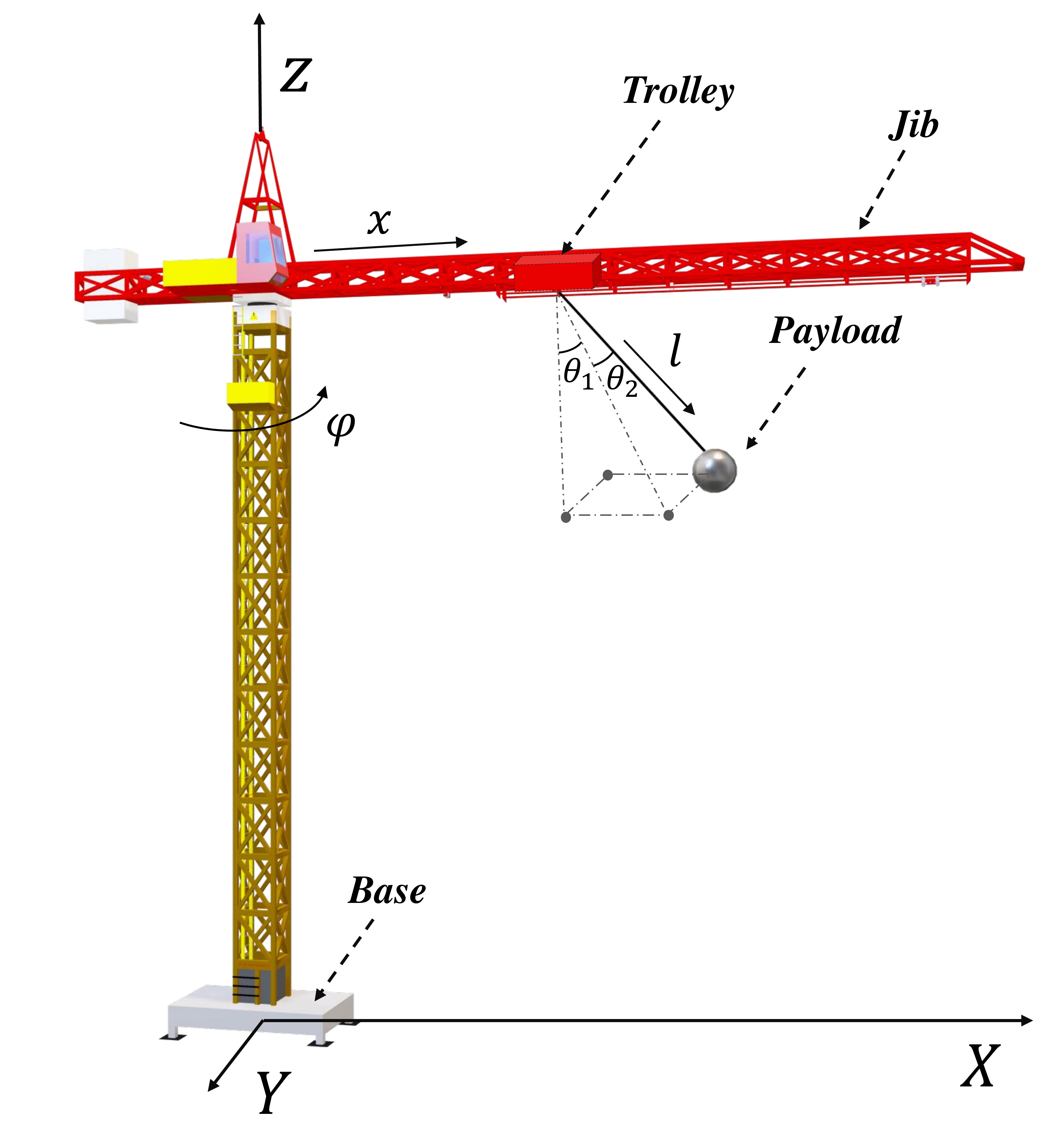}
    \caption{Schematic diagram of the underactuated rotary tower crane system.}
    \label{fig:model}
\end{figure}

Consider the underactuated rotary tower crane system shown in Fig.~\ref{fig:model}. The system mainly consists of a slewing mechanism, a trolley, a jib, a hoisting rope, and a payload. The slewing mechanism drives the jib to rotate about the base, the trolley moves along the jib direction, and the payload undergoes spatial swing under the actuated motion.

For controller design and stability analysis, the system dynamics are rewritten as
\begin{equation}
\label{eq:full_dyn}
M(\bm q)\ddot{\bm q}+C(\bm q,\dot{\bm q})\dot{\bm q}+G(\bm q)
=\bm U+\bm D+\bm d_a(t),
\end{equation}
where $\bm q=[\alpha,x,\theta_1,\theta_2]^T$ denotes the vector of generalized coordinates, $\alpha$ and $x$ are the jib slew coordinate and trolley displacement, respectively, and $\theta_1$ and $\theta_2$ are the two swing angles of the payload in three-dimensional space; $M(\bm q)\in\mathbb R^{4\times4}$ is the inertia matrix, $C(\bm q,\dot{\bm q})\in\mathbb R^{4\times4}$ denotes the Coriolis/centripetal matrix, $G(\bm q)\in\mathbb R^4$ is the gravity vector, $\bm U=[\tau,F,0,0]^T$ is the control input vector, $\bm D\in\mathbb R^4$ is the damping vector, and $\bm d_a(t)=[\tau_d(t),F_d(t),0,0]^T$ is the matched external disturbance vector acting on the actuated channels. Here, $\tau$ and $F$ denote the jib slew torque and trolley driving force, respectively.

\subsection{Control Objectives}
The control objectives are as follows.
\begin{enumerate}
    \item The jib slew coordinate and trolley displacement accurately track the reference trajectories and reach the desired position within finite time;
    \item The payload swing is effectively suppressed during transportation.
\end{enumerate}
Define the actuated tracking error as
\begin{equation}
\label{eq:error_def}
    \bm e=\bm\varphi-\bm\varphi_r=[e_\alpha,e_x]^T,
\end{equation}
where $\bm\varphi=[\alpha,x]^T$ denotes the actuated state vector, and $\bm\varphi_r=[\alpha_r,x_r]^T$ denotes the reference trajectory vector. Accordingly, the control objective for the actuated states can be written as
\begin{equation}
\label{eq:control_objective}
\lim_{t\to t_m}[e_\alpha(t),\dot e_\alpha(t),e_x(t),\dot e_x(t)]^T=\bm0,
\end{equation}
where $t_m$ denotes the convergence time of the actuated tracking errors. Meanwhile, the payload swing angles $\theta_1$ and $\theta_2$ are required to remain small and gradually decay during the closed-loop motion.

Considering the point-to-point transportation task, the reference trajectory converges to a constant after a prescribed time so as to guarantee smooth transportation and ensure that the payload finally rests at the desired location. Let it satisfy
\begin{equation}
\label{eq:ref_condition}
\begin{aligned}
&\bm\varphi_r(t),\dot{\bm\varphi}_r(t),\ddot{\bm\varphi}_r(t)\in L_\infty,\\
&\bm\varphi_r(0)=\bm\varphi_{r0},\quad \dot{\bm\varphi}_r(0)=\bm0,\quad \ddot{\bm\varphi}_r(0)=\bm0,\\
&\bm\varphi_r(t)=\bm\varphi_t,\quad \dot{\bm\varphi}_r(t)=\bm0,\quad \ddot{\bm\varphi}_r(t)=\bm0,\quad t\ge T,
\end{aligned}
\end{equation}
where $\bm\varphi_{r0}$ and $\bm\varphi_t$ denote the initial reference position and desired position, respectively, and $T$ is the desired transportation time satisfying $T\le t_m$.

\begin{assumption}
\label{ass:swing_range}
In the closed-loop operating region under consideration, the payload swing angles satisfy $\theta_1(t),\theta_2(t)\in(-\pi/2,\pi/2)$\cite{Liu2021Nonlinear,Zhang2022AdaptiveNN}.
\end{assumption}

\section{Controller Design}

\subsection{Disturbance Indicator}
Premultiplying \eqref{eq:full_dyn} by $M^{-1}(\bm q)$ yields
\begin{equation}
\label{eq:qddot_full}
\ddot{\bm q}=M^{-1}(\bm q)\left(\bm U+\bm D+\bm d_a(t)
-C(\bm q,\dot{\bm q})\dot{\bm q}-G(\bm q)\right).
\end{equation}
By extracting the first two rows of \eqref{eq:qddot_full}, the actuated subsystem can be expressed as
\begin{equation}
\label{eq:actuated_dyn}
\ddot{\bm\varphi}
=\frac{1}{\det(M)}\left(P\bm u+\bm h(\bm q,\dot{\bm q})\right)
+\bm\Delta(t),
\end{equation}
where $\ddot{\bm\varphi}=[\ddot{\alpha},\ddot{x}]^T$ is the acceleration vector of the actuated channels, $\bm u=[\tau,F]^T$ is the actual control input, $P\in\mathbb R^{2\times2}$ is the equivalent input matrix, $\bm h(\bm q,\dot{\bm q})$ is the nonlinear dynamic term computed from known model parameters and measurable states, and $\bm\Delta(t)\in\mathbb R^2$ is the lumped uncertainty composed of residual coupling terms, parameter errors, unmodeled dynamics, and matched external disturbances.

\begin{assumption}
\label{ass:lumped_uncertainty}
The lumped uncertainty $\bm\Delta(t)$ is bounded, that is, there exists a positive constant $\bar\Delta$ such that $\|\bm\Delta(t)\|\leq \bar\Delta$\cite{Yang2020ShipNN,Zhang2023Robust}.
\end{assumption}

Using the following three-layer feedforward neural network structure\cite{Yang2020ShipNN,Zhang2023Robust}, the lumped uncertainty $\bm\Delta(t)$ can be represented as
\begin{equation}
\label{eq:nn_ideal}
\bm\Delta(t)=W^{*T}\sigma(V^{*T}\bm z)+\bm\epsilon,
\end{equation}
where $W^*$ denotes the bounded output-layer weight matrix, $V^*$ denotes the bounded input-layer weight matrix, $\bm\epsilon$ is the neural-network approximation error satisfying $\|\bm\epsilon\|\le \bar\epsilon$, and $\sigma(\cdot)$ denotes the activation function selected as $\sigma(\eta)=\tanh(\eta)$ with $\bm z=[e_\alpha,e_x,\dot\alpha,\dot x,\theta_1,\theta_2,1]^T$.

The estimate of the lumped uncertainty is written as\cite{Zhang2023Robust}
\begin{equation}
\label{eq:Delta_hat}
\hat{\bm\Delta}=\hat W^T\sigma(\hat V^T\bm z)=\hat W^T\hat\sigma,
\end{equation}
where $\hat W$ and $\hat V$ are the estimates of $W^*$ and $V^*$, respectively, and $\hat\sigma=\sigma(\hat V^T\bm z)$.

\subsection{Robust Tracking Control via Adaptive Neural-Network Triggering}

For the actuated state variables, the nonlinear integral finite-time sliding manifold is defined as\cite{Sun2019Integral,Yu2005TSM,Qian2024HSMA}
\begin{equation}
\label{eq:sliding_surface}
\bm\zeta=\dot{\bm e}+B\,\sig(\bm e)^\beta
+K_I\int_0^t\sig(\bm e(\tau))^\gamma\,d\tau ,
\end{equation}

where $\bm e=[e_\alpha,e_x]^T$ is the actuated tracking error vector,
$\bm\zeta=[\zeta_\alpha,\zeta_x]^T$ is the sliding variable,
$B=\mathrm{diag}(b_1,b_2)$ and $K_I=\mathrm{diag}(c_1,c_2)$ with $b_1,b_2,c_1,c_2>0$.
Moreover, $\sig(\cdot)^\mu$ denotes the signed power function, i.e., for any vector $\bm y=[y_1,y_2]^T$, $\sig(\bm y)^\mu=[|y_1|^\mu\sgn(y_1),|y_2|^\mu\sgn(y_2)]^T$, and the parameters $\beta$ and $\gamma$ are selected as $0.5<\beta<1,\quad\gamma=2\beta-1$.

According to \eqref{eq:actuated_dyn}, differentiating \eqref{eq:sliding_surface} yields
\begin{equation}
\label{eq:zeta_dyn}
\begin{aligned}
\dot{\bm\zeta}={}&
\frac{1}{\det(M)}\left(P\bm u+\bm h\right)-\ddot{\bm\varphi}_r
+B\beta |\bm e|^{\beta-1}\dot{\bm e}\\
&+K_I\sig(\bm e)^\gamma+\bm\Delta(t).
\end{aligned}
\end{equation}

To determine whether neural-network compensation should be activated, a weighted sliding indicator is introduced to measure the deviation from the sliding-manifold neighborhood. When the weighted sliding variable is large, neural-network compensation is activated to enhance disturbance rejection; otherwise, the compensation output is frozen to reduce redundant compensation and suppress local swing.

Define the weighted sliding indicator as~\cite{Zhang2023Robust}
\begin{equation}
\label{eq:Qinf}
    Q_\infty(t)=\|\Lambda_Q\bm\zeta(t)\|_\infty
    =\max\{\lambda_\alpha|\zeta_\alpha|,\lambda_x|\zeta_x|\},
\end{equation}
where $\Lambda_Q=\mathrm{diag}(\lambda_\alpha,\lambda_x)$, and $\lambda_\alpha,\lambda_x$ are positive constants.

Given a positive constant $Q_d$, which specifies the dead-zone width around the sliding manifold, the activation function is defined as
\begin{equation}
\label{eq:fq}
f_Q(t)=
\begin{cases}
1, & Q_\infty(t)>Q_d,\\
0, & Q_\infty(t)\le Q_d.
\end{cases}
\end{equation}

The control law is chosen as
\begin{equation}
\label{eq:control_law}
\begin{aligned}
\bm u={}&\left[\frac{P}{\det(M)}\right]^{-1}
\Big(
-\frac{1}{\det(M)}\bm h+\ddot{\bm\varphi}_r\\
&-B\beta|\bm e|^{\beta-1}\dot{\bm e}
-K_I\sig(\bm e)^\gamma
-\bm u_{sw}-\bm u_{nn}
\Big),
\end{aligned}
\end{equation}
where the robust sliding mode term is
\begin{equation}
\label{eq:usw}
\bm u_{sw}=k_1\bm\zeta+k_2\frac{\bm\zeta}{\|\bm\zeta\|}
+K_c\bm\zeta ,
\end{equation}
where $K_c=\mathrm{diag}(k_{c1},k_{c2})$,
$k_1$, $k_2$, $k_{c1}$, and $k_{c2}$ are positive constants,
and $\bm\zeta/\|\bm\zeta\|$ is set to $\bm0$ when $\bm\zeta=\bm0$.
The neural-network compensation term is
\begin{equation}
\label{eq:unn}
    \bm u_{nn}=f_Q\hat{\bm\Delta}+(1-f_Q)\bm u_{nn}^d .
\end{equation}
The weight update law is given by\cite{Yang2020ShipNN,Zhang2023Robust}
\begin{equation}
\label{eq:adaptive_law}
\begin{aligned}
\dot{\hat W} &=
 f_Q\,\Gamma_W(\hat\sigma-\hat\sigma'\hat V^T\bm z)\bm\zeta^T,\\
\dot{\hat V} &=
 f_Q\,\Gamma_V\bm z(\hat\sigma'\hat W\bm\zeta)^T,
\end{aligned}
\end{equation}
where $\Gamma_W$ and $\Gamma_V$ are positive definite learning-rate matrices, and $\hat\sigma'=\sigma'(\hat V^T\bm z)$.
When $Q_\infty>Q_d$, the neural-network compensation and adaptive law are activated; when $Q_\infty\le Q_d$, the actual neural-network compensation is frozen at its value before entering the dead zone, i.e., $\bm u_{nn}^d=\bm u_{nn}(t_d^-)$, and the weight estimates stop updating.

\section{Stability Analysis}

Define the weight estimation errors as $\tilde W=W^*-\hat W$ and $\tilde V=V^*-\hat V$. Since $W^*$ and $V^*$ are constant ideal weights, one has $\dot{\tilde W}=-\dot{\hat W}$ and $\dot{\tilde V}=-\dot{\hat V}$.

Define the compact set of parameter errors\cite{Yang2020ShipNN,Zhang2023Robust} as $\mathcal B=\{(\tilde W,\tilde V):\|\tilde W\|\le \chi_W,\ \|\tilde V\|\le \chi_V\}$, where $\chi_W$ and $\chi_V$ are the radii of the compact set $\mathcal B$. For a given compact set $\mathcal B$, there exist positive constants $j_W$, $j_V$, and $j_\Delta$ such that $\|\hat W\|\leq j_W$, $\|\hat V\|\leq j_V$, and $\|\hat{\bm\Delta}\|\leq j_\Delta$.

Define the neural-network estimation error as
\begin{equation}
\label{eq:nn_estimation_error}
\begin{aligned}
\bm\omega(t)
={}&\bm\Delta(t)-\hat{\bm\Delta}(t) \\
={}&-\hat W^T\sigma(\hat V^T\bm z)
+W^{*T}\sigma(V^{*T}\bm z)+\bm\epsilon .
\end{aligned}
\end{equation}
Expanding $\sigma(V^{*T}\bm z)$ about $\hat V^T\bm z$ by Taylor series gives
\begin{equation}
\label{eq:sigma_taylor}
\sigma(V^{*T}\bm z)=\hat\sigma+
\hat\sigma'\tilde V^T\bm z+O\left(\|\tilde V^T\bm z\|^2\right),
\end{equation}
where $O(\|\tilde V^T\bm z\|^2)$ denotes the higher-order remainder term of the Taylor expansion. Substituting \eqref{eq:sigma_taylor} into \eqref{eq:nn_estimation_error} gives
\begin{equation}
\label{eq:Delta_decomp}
\begin{aligned}
\bm\omega(t)
={}&\tilde W^T(\hat\sigma-\hat\sigma'\hat V^T\bm z)
+\hat W^T\hat\sigma'\tilde V^T\bm z
+\bm w(t),
\end{aligned}
\end{equation}
where $\bm w(t)=\tilde W^T\hat\sigma'V^{*T}\bm z+W^{*T}O\left(\|\tilde V^T\bm z\|^2\right)+\bm\epsilon$. For a given compact set $\mathcal B$, there exists a positive constant $\bar w$ such that
\begin{equation}
\label{eq:w_bound}
    \|\bm w(t)\|\leq \bar w .
\end{equation}

During the dead-zone phase, define the frozen residual as $\bm\omega_d(t)=\bm\Delta(t)-\bm u_{nn}^d$.
\begin{assumption}
\label{ass:deadzone}
The frozen residual $\bm\omega_d(t)$ during the dead-zone phase is bounded, i.e., there exists a positive constant $\bar\omega_d$ such that $\|\bm\omega_d(t)\|\leq \bar\omega_d$.
\end{assumption}

\begin{lemma}
\label{lem:finite_time}
Let $V(x)$ be a continuously differentiable positive definite function. If there exist constants $c>0$ and $\rho\in(0,1)$ such that\cite{Bhat2000Finite,Yu2005TSM,Dong2025Blimp}
\begin{equation}
    \dot V(x)\le -cV^\rho(x),
\end{equation}
then the system state converges to the origin in finite time, and the settling time satisfies
\begin{equation}
    T\le \frac{V^{1-\rho}(0)}{c(1-\rho)} .
\end{equation}
\end{lemma}

\begin{theorem}
\label{thm:stability}
Under Assumptions~\ref{ass:swing_range}--\ref{ass:deadzone}, consider the closed-loop system composed of \eqref{eq:control_law}--\eqref{eq:unn} and the adaptive law \eqref{eq:adaptive_law}. If $k_1>0$ and $k_2>\bar\eta$ with $\bar\eta=\max\{\bar w,\bar\omega_d\}$, then $\bm\zeta$, $\tilde W$, and $\tilde V$ remain bounded for all time, and the sliding variable reaches $\bm\zeta=0$ in finite time.
\end{theorem}

Construct the composite Lyapunov function
\begin{equation}
\label{eq:Vall}
\mathcal V_{all}=
\frac{1}{2}\bm\zeta^T\bm\zeta
+\frac{1}{2}\tr(\tilde W^T\Gamma_W^{-1}\tilde W)
+\frac{1}{2}\tr(\tilde V^T\Gamma_V^{-1}\tilde V).
\end{equation}
From \eqref{eq:zeta_dyn} and the control law \eqref{eq:control_law}, the closed-loop sliding dynamics are
\begin{equation}
\label{eq:zeta_closed}
    \dot{\bm\zeta}=-\bm u_{sw}-\bm u_{nn}+\bm\Delta(t).
\end{equation}

When $Q_\infty>Q_d$, $f_Q=1$ and $\bm u_{nn}=\hat{\bm\Delta}$. The derivative of \eqref{eq:Vall} satisfies
\begin{equation}
\dot{\mathcal V}_{all}
\le
-\bm\zeta^T\bm u_{sw}+\bm\zeta^T\bm w(t).
\end{equation}
Using \eqref{eq:usw} and \eqref{eq:w_bound}, and denoting $\lambda_c=\lambda_{\min}(K_c)\ge0$, one obtains
\begin{equation}
\dot{\mathcal V}_{all}
\le -(k_1+\lambda_c)\|\bm\zeta\|^2-(k_2-\bar w)\|\bm\zeta\|\le0 .
\end{equation}

When $Q_\infty\le Q_d$, one has $f_Q=0$, the actually injected neural-network compensation remains at $\bm u_{nn}^d$, and the weight estimates are no longer updated. At this moment, the parameter-energy terms in \eqref{eq:Vall} are constants, and
\begin{equation}
\dot{\mathcal V}_{all}
=\bm\zeta^T(-\bm u_{sw}+\bm\omega_d(t))
\le -(k_1+\lambda_c)\|\bm\zeta\|^2-(k_2-\bar\omega_d)\|\bm\zeta\|.
\end{equation}
When $k_2>\bar\eta=\max\{\bar w,\bar\omega_d\}$, it holds in both the $f_Q=1$ and $f_Q=0$ cases that $\dot{\mathcal V}_{all}\le 0$, and thus $\mathcal V_{all}(t)\le \mathcal V_{all}(0)$. Therefore, $\bm\zeta$, $\tilde W$, and $\tilde V$ are bounded.

Choose $\mathcal V_\zeta=\frac{1}{2}\bm\zeta^T\bm\zeta$.
Combining the estimates in the activation phase and the dead-zone phase yields
\begin{equation}
\label{eq:Vzeta_dot}
\dot{\mathcal V}_\zeta
\le -(k_1+\lambda_c)\|\bm\zeta\|^2-(k_2-\bar\eta)\|\bm\zeta\|.
\end{equation}
Since $\|\bm\zeta\|=\sqrt{2}\mathcal V_\zeta^{1/2}$, it follows that
\begin{equation}
\dot{\mathcal V}_\zeta
\le -2(k_1+\lambda_c)\mathcal V_\zeta
-\sqrt{2}(k_2-\bar\eta)\mathcal V_\zeta^{1/2}.
\end{equation}
By Lemma~\ref{lem:finite_time}, the sliding variable reaches $\bm\zeta=0$ in finite time, and the reaching time satisfies $T_r\le \dfrac{\sqrt{2\mathcal V_\zeta(0)}}{k_2-\bar\eta}$.

From the sliding-manifold definition \eqref{eq:sliding_surface},
$\bm\zeta=\bm0$ can be written as
\begin{equation}
\label{eq:sliding_dynamics}
\dot{\bm e}
=
-B\sig(\bm e)^\beta
-K_I\int_0^t \sig(\bm e(\tau))^\gamma d\tau,
\qquad t\geq T_r .
\end{equation}

Define $\bm z_1=\int_0^t\sig(\bm e(\tau))^\gamma d\tau$ and $\bm z_2=\bm e$. Then
\begin{equation}
\label{eq:slide_states}
\dot{\bm z}_1=\sig(\bm z_2)^\gamma,\qquad
\dot{\bm z}_2=-K_I\bm z_1-B\sig(\bm z_2)^\beta .
\end{equation}
Consider the positive definite function
\begin{equation}
\mathcal V_s=\frac{1}{2}\bm z_1^TK_I\bm z_1+
\sum_{i=1}^2\frac{|z_{2i}|^{\gamma+1}}{\gamma+1} .
\end{equation}
Its derivative satisfies
\begin{equation}
    \dot{\mathcal V}_s
    =-\sum_{i=1}^2 b_i|z_{2i}|^{\beta+\gamma}\le0 .
\end{equation}
From $\dot{\mathcal V}_s\equiv0$ and \eqref{eq:slide_states}, one obtains $\bm z_2=\bm0$ and $\dot{\bm z}_2=-K_I\bm z_1$. Since $K_I>0$, remaining in the invariant set requires $\bm z_1=\bm0$. Hence, the largest invariant set is the origin, and the origin of the reduced autonomous system is asymptotically stable. Moreover, under the dilation weights $(r_1,r_2)=(\beta,1)$, because $\gamma=2\beta-1$, the vector field in \eqref{eq:slide_states} has homogeneous degree $d=\beta-1<0$. Therefore, according to the finite-time homogeneity result in \cite{Bhat2000Finite}, the actuated tracking errors converge to zero in finite time on the sliding manifold.

\section{Simulation Results and Analysis}
In this section, three comparative simulations are carried out
in MATLAB/Simulink to verify the tracking, swing suppression,
and disturbance rejection performance of the proposed controller.
PID and LQR are used as benchmark methods in the first two
comparisons, while the third comparison investigates the effect
of the dead-zone freezing mechanism by comparing the proposed
controller with and without this mechanism.

The system parameters are chosen as the payload mass $m_p=1~\mathrm{kg}$, trolley mass $m_t=7~\mathrm{kg}$, rope length $l=0.5~\mathrm{m}$, gravitational acceleration $g=9.8~\mathrm{m/s^2}$, and jib rotational inertia $J=6.8~\mathrm{kg\cdot m^2}$. The control inputs are the jib slew torque $\tau$ and trolley driving force $F$.

The initial conditions are selected as $\alpha(0)=0$, $x(0)=0$, $\theta_1(0)=0$, and $\theta_2(0)=0$, and all initial velocities are set to zero.

The controller parameters are set as $k_1=0.5$, $k_2=0.5$, $k_{c1}=k_{c2}=1$, $b_1=b_2=80$, $c_1=c_2=0.1$, $\beta=5/7$, $\gamma=3/7$, $\lambda_\alpha=\lambda_x=1$, and $Q_d=0.05$. The neural network uses $7$ input nodes, $7$ hidden-layer nodes, and $2$ output nodes, with learning gains selected as $\Gamma_W=50I$ and $\Gamma_V=50I$.

A seventh-order smooth polynomial is adopted for the reference trajectory of the actuated coordinates to balance transportation smoothness and terminal positioning requirements\cite{Fang2012MotionPlanning}. Let $T_f=5~\mathrm{s}$. Then
\begin{equation}
\label{eq:sim_reference}
\bm\chi_r(t)=
\begin{cases}
\begin{aligned}
\bm\chi_{r0}
&+\left[35\left(\dfrac{t}{T_f}\right)^4
-84\left(\dfrac{t}{T_f}\right)^5
+70\left(\dfrac{t}{T_f}\right)^6\right.\\
&\left.\quad -20\left(\dfrac{t}{T_f}\right)^7\right]
(\bm\chi_t-\bm\chi_{r0}),\quad t\in[0,T_f]
\end{aligned}\\[1mm]
\bm\chi_t, \quad t>T_f,
\end{cases}
\end{equation}
where $\bm\chi_r(t)=[\alpha_r(t),x_r(t)]^T$, $\bm\chi_{r0}=[0,0]^T$, and $\bm\chi_t=[\pi/4,0.5]^T$.

\subsection{Case 1: Short-Duration Pulse Disturbance}
\begin{figure}[!t]
    \centering
    \includegraphics[width=0.98\linewidth]{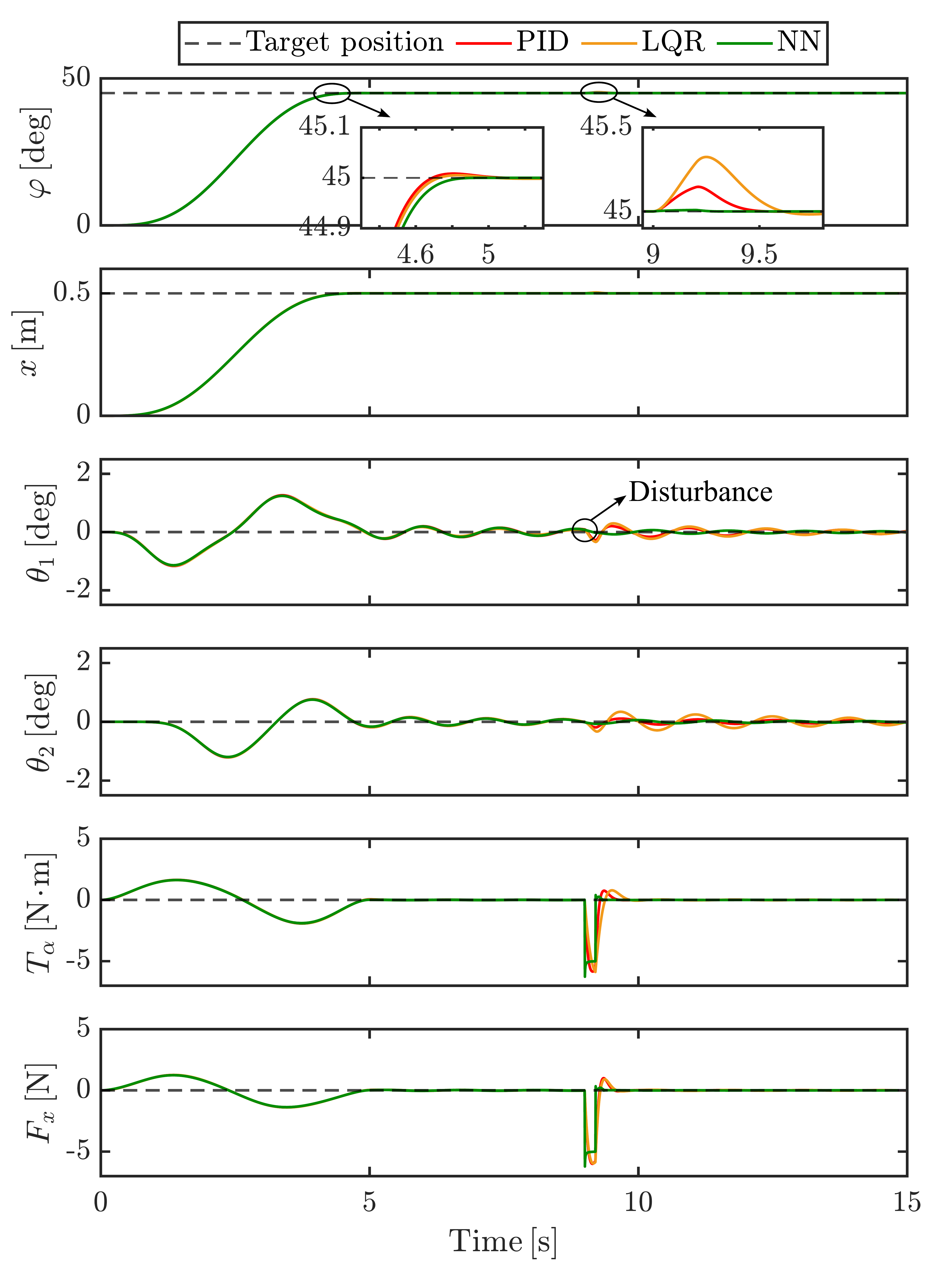}
    \caption{Tracking performance under a short-duration pulse disturbance.}
    \label{fig:sim_pulse_tracking}
\end{figure}

In Case 1, a short-duration pulse disturbance with amplitude $5$ is applied to the actuated channels over $8\le t<8.2~\mathrm{s}$. The corresponding tracking responses, swing-angle responses, and control inputs are shown in Fig.~\ref{fig:sim_pulse_tracking}.

Fig.~\ref{fig:sim_pulse_tracking} shows that all three controllers accomplish reference trajectory tracking, but the proposed method yields the smallest deviation after the pulse disturbance. The maximum tracking errors in the jib slew angle for PID, LQR, and the proposed method are $0.1464^\circ$, $0.3242^\circ$, and $0.0085^\circ$, respectively, while the maximum tracking errors in trolley displacement are $3.018\times10^{-3}\,\mathrm{m}$, $3.539\times10^{-3}\,\mathrm{m}$, and $2.236\times10^{-4}\,\mathrm{m}$, respectively. The corresponding maximum swing angles of $\theta_1$ are $0.2766^\circ$, $0.3388^\circ$, and $0.1267^\circ$, and those of $\theta_2$ are $0.1906^\circ$, $0.3400^\circ$, and $0.0812^\circ$, respectively. These results indicate that under a short-duration pulse disturbance, the proposed method maintains both high tracking accuracy and small swing-angle responses.

\subsection{Case 2: Combined Pulse and Persistent Disturbances}
\begin{figure}[!t]
    \centering
    \includegraphics[width=0.98\linewidth]{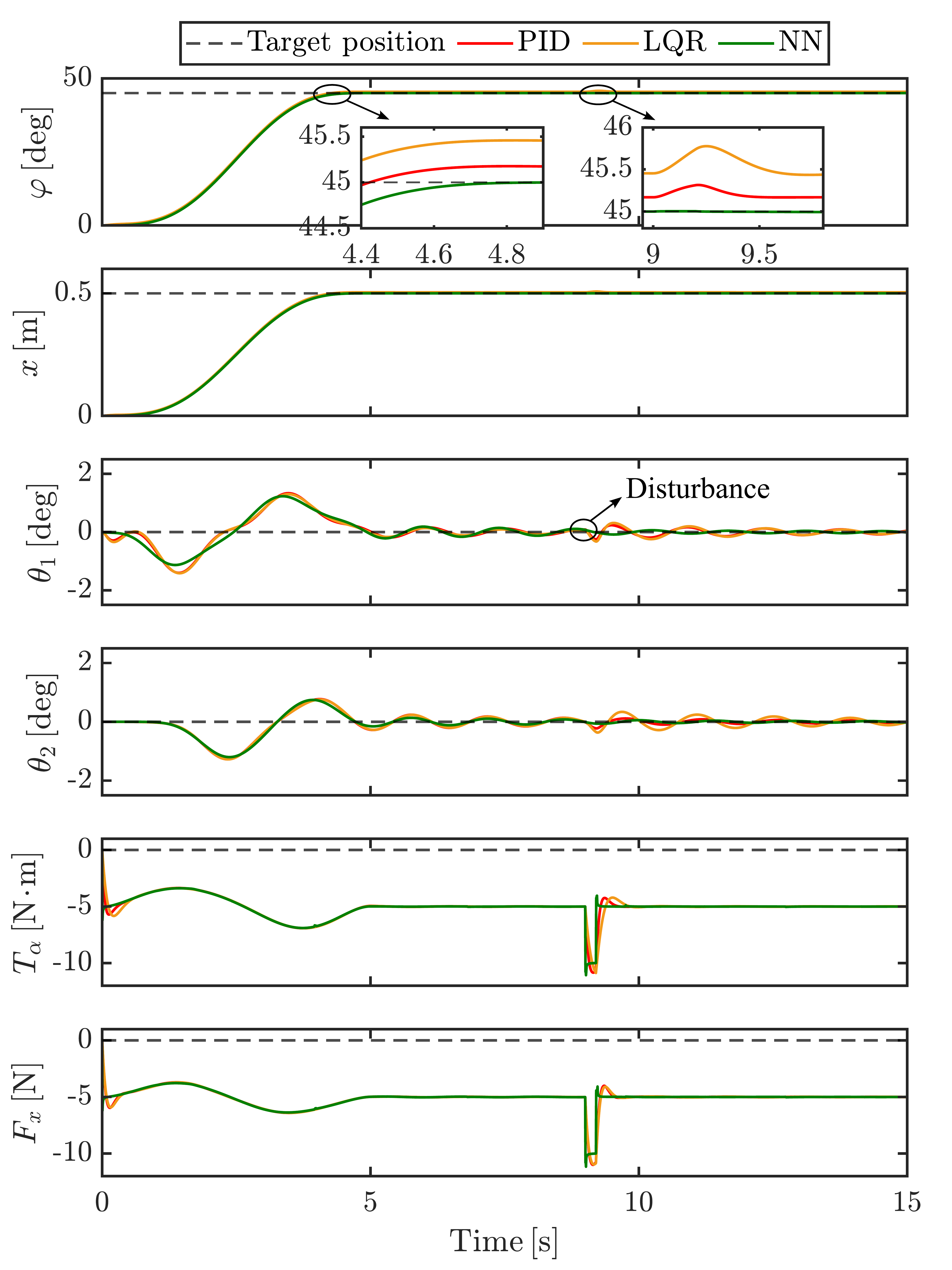}
    \caption{Tracking performance under combined pulse and persistent disturbances.}
    \label{fig:sim_disturbance_tracking}
\end{figure}

In Case 2, on the basis of Case 1, persistent disturbances with amplitude $5$ are further added to both the jib slew torque channel and the trolley driving-force channel. The simulation results are shown in Fig.~\ref{fig:sim_disturbance_tracking}.

Fig.~\ref{fig:sim_disturbance_tracking} shows that under the combined action of persistent disturbances and short-duration pulse disturbances, the deviations and fluctuations of PID and LQR increase significantly, whereas the proposed method still maintains small errors. The maximum tracking errors in the jib slew angle for the three controllers are $0.3148^\circ$, $0.7769^\circ$, and $0.0081^\circ$, respectively, and the maximum tracking errors in trolley displacement are $6.143\times10^{-3}\,\mathrm{m}$, $7.487\times10^{-3}\,\mathrm{m}$, and $1.597\times10^{-4}\,\mathrm{m}$, respectively. In addition, for the proposed method, the maximum swing angles of $\theta_1$ and $\theta_2$ are only $0.0863^\circ$ and $0.0636^\circ$, the residual swing angles are $0.0457^\circ$ and $0.0379^\circ$, and the peak-to-peak steady-state fluctuations are $0.0827^\circ$ and $0.0703^\circ$, all of which are significantly smaller than those of PID and LQR. This indicates that the proposed method still maintains favorable tracking and swing suppression performance under persistent external disturbances.

\subsection{Case 3: Effect of the Switching Mechanism}
\begin{figure}[!t]
    \centering
    \includegraphics[width=0.96\linewidth]{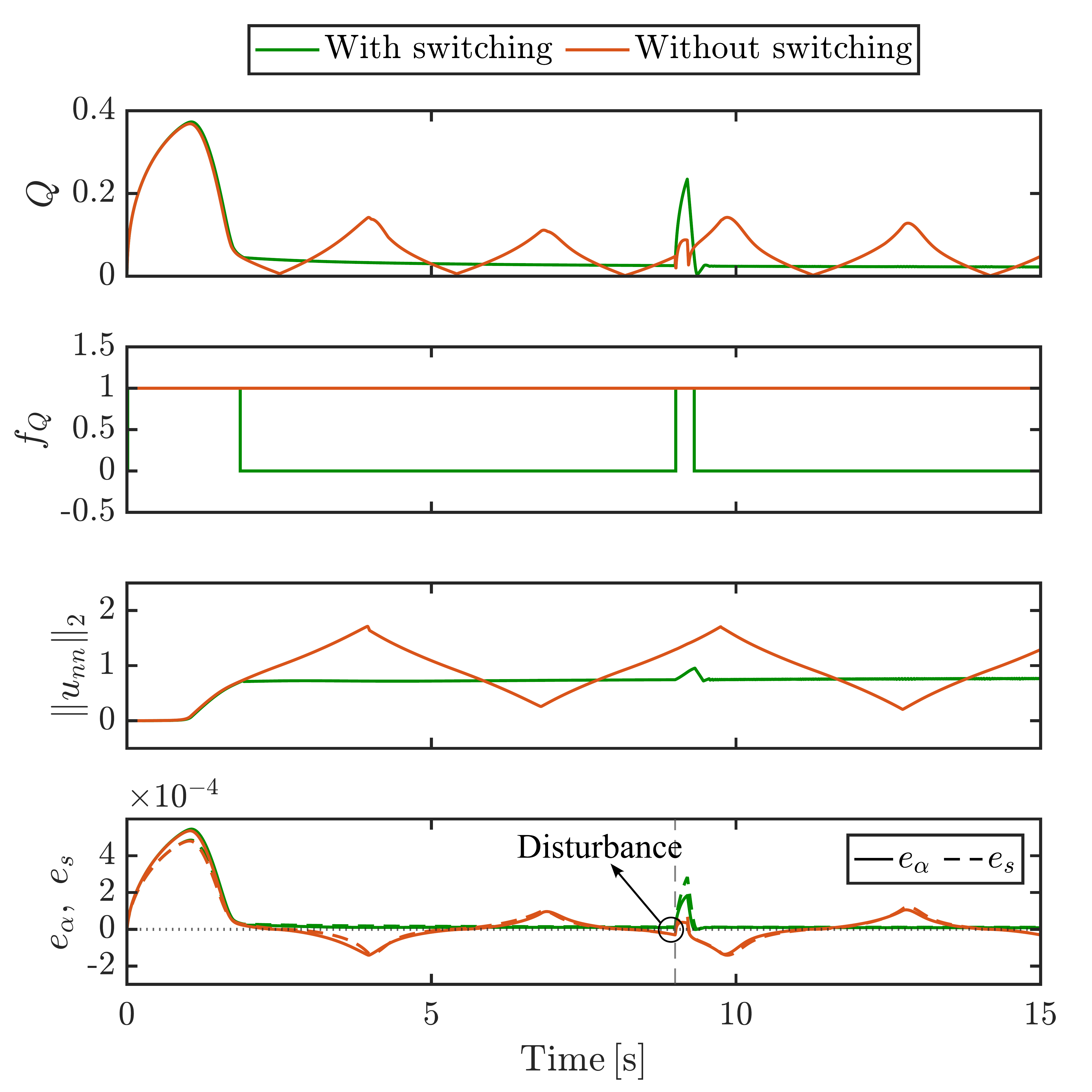}
    \caption{Comparison with and without the switching mechanism.}
    \label{fig:sim_switching_comparison}
\end{figure}

In Case 3, under the same disturbance conditions as in Case 2, the neural-network compensation with switching is compared with that without switching. The comparison results are shown in Fig.~\ref{fig:sim_switching_comparison}.

Fig.~\ref{fig:sim_switching_comparison} shows that both compensation schemes can accomplish the trajectory tracking task. Compared with the case without switching, introducing the switching mechanism makes the neural-network injection around the sliding manifold more restrained, and improves the peak deviation, recovery time, and steady-state fluctuation, indicating that the dead-zone activation mechanism can effectively mitigate the adverse influence of redundant compensation.

\section{Conclusion}
A neural-network-triggered nonlinear integral finite-time sliding mode control method has been proposed in this paper. Outside the sliding-manifold neighborhood, the neural network compensates the lumped uncertainty online, whereas inside the dead zone the compensation output is frozen to suppress local redundant injection. Theoretical analysis proves boundedness of the closed-loop variables, finite-time reaching of the sliding variable, and finite-time convergence of the actuated tracking errors on the sliding manifold. Simulation results show that the proposed method maintains favorable tracking and swing suppression performance under both pulse disturbances and persistent disturbances, and outperforms the benchmark PID and LQR controllers overall.

\end{document}